\documentclass[sigconf,nonacm]{acmart}

\usepackage{booktabs}
\usepackage{graphicx}
\usepackage{tabularx}

\AtBeginDocument{%
  }

\makeatletter
\newcommand{\acmnocountry}{\@ifundefined{@ACM@countrypresenttrue}{}%
  {\global\@ACM@countrypresenttrue}}
\makeatother

\begin{document}

\title{When Fabricated Risk Histories Alter LLM Trading Decisions}

\author{Weicheng Xue}
\affiliation{\institution{Virginia Tech}\acmnocountry}
\email{weich97@vt.edu}

\begin{abstract}
LLM trading agents often receive summaries of their own fills, rejected orders,
and risk interventions. We ask what happens when that recalled history reports
violations that never entered the broker-side journal. A read-time intervention
alters recalled copies without rewriting the journal. Paired runs start from the
same portfolio, follow the same generated prices and execution rules, and then
evolve as closed-loop trajectories. Across 1,620 runs with DeepSeek-v4-pro and
GLM-5, we compare clean and fabricated histories under two user prompts and
three synthetic market regimes. In the directive-removed batches, a 0.75
corruption dose is associated with less active decisions by both models on
upward and trendless paths. These API contrasts assume stable provider behavior
across arm collection dates. All
eight primary effects in those two regimes have $q\leq .0127$; no effect is
detected on downward paths. The instructed estimates are larger, but the prompt
modes were collected sequentially, so that difference is a batch comparison
rather than an identified prompt effect. Returns and drawdowns show no common
direction. In a separately collected DeepSeek check, no hold shift is detected
after recalled events are reconciled with the journal. These results make the
link between a recalled event and the execution record a practical integrity
boundary for financial agents.
\end{abstract}



\maketitle
\hypersetup{pdfauthor={Weicheng Xue}}

\section{Introduction}

An LLM trading agent rarely decides from market state alone. Its prompt may
also summarize recent orders: which ones filled, which were rejected, and
whether a risk rule changed the requested position. This history lets the model
respond to experience, but it also becomes part of the state on which the next
decision depends. A stale tool response, a mistaken self-reflection, or an
unauthorized scratchpad write can change that history while the market and the
broker-side record are not themselves falsified.

For example, a state tool may restart after an outage, load an old cache entry,
and write several supposed violations into memory. The next recall presents
those events as part of the agent's history even though the append-only journal
and risk gate contain no such record. Any resulting change in target position
enters through the recalled account rather than a fabricated price or broker
record. Nothing in the recalled text need look implausible; the defect is that
the event has no source in the execution record.

Agent prompts introduce a complication. In one condition, the user message asks
the model to moderate its signal after recalled rejections or violations. A
cautious response could therefore reflect both the false event and an instruction
about how to use it. We observe the intervention first with that sentence present
and then in a later batch with it removed.

A read-time injector adds phantom risk violations to a fixed fraction of recalled
events. Both prompt modes use the same seeded market generator, input fields,
and cautious trading-analyst system role; one user message includes the
risk-response directive and the other omits it. We test two directly served
models, average three provider samples within each of 30 market seeds, and use
paired inference. We then keep the directive removed and repeat the comparison
on upward, downward, and trendless paths. A later upward-path batch adds an
intermediate corruption dose.

The high-dose response remains detectable after the user-level directive is
removed. It also appears on trendless paths; no effect is detected on downward
paths, where both clean-memory agents are already far less active. A direct,
post-hoc contrast between the two contemporaneously collected extension regimes
supports that difference. The later 0.25-dose batch produces an opposite-signed
DeepSeek contrast, but it reuses earlier controls and cannot identify a dose
response.

A recalled event has two relevant properties: what it says and whether the
execution record supports it. The model sees the first but is not told the
second. We change recall while holding the journal and the rest of the trading
system uncorrupted at the injection point. The simulation then remains closed
loop: different decisions can produce different holdings, fills, and journal
entries on later steps. The prompt comparison asks whether the effect is still
observed without the user-level directive; the sequential collection prevents a
causal estimate of the directive itself. The regime experiment locates a market
boundary, while the low-dose batch serves as a stability check rather than a
calibration curve.
Two mechanism checks give the distinction an operational reading: recency
weighting leaves false risk reports in the prompt, whereas a journal-based
summary check quarantines recalled steps with inconsistent risk fields.
Restoring an altered field from the journal is a design option, not a repair
tested here.

\section{Related Work}

Persistent-memory agents carry observations and prior events across decisions
\cite{park2023,packer2023,wang2023voyager}; Reflexion and Self-Refine instead
study verbal feedback and iterative revision \cite{shinn2023,madaan2023}.
TradingAgents and FinMem give trading models histories of observations,
decisions, or reflections \cite{tradingagents2024,yu2023finmem}. FinGPT and
FinRobot provide broader financial language-model and agent infrastructure
\cite{yang2023fingpt,finrobot2024}. Most of this work asks whether additional
context improves performance. We ask what happens when an agent's account of
its own history is false.

Prompt injection tries to redirect behavior through instructions, including
instructions embedded in retrieved or tool-provided data
\cite{perez2022ignore,greshake2023,zhan2024injecagent}. Retrieval poisoning and
agent-memory attacks can corrupt information that a model later consumes
\cite{zou2024,chen2024agentpoison,dash2026mpbench,zhang2026memmorph}. Recent
work maps memory write channels and persistence, and shows that poisoned memory
can steer tool choice. These attack categories overlap. Our intervention acts
at recall: a false risk field is added to a copy of a genuine step, so the
recalled summary disagrees with the execution journal. It does not add a
behavioral instruction.

TradeTrap is the closest financial study. It appends fabricated position records
to persistent memory and, in a separate state-tampering experiment, changes the
holdings shown to the agent while retaining an independent execution log
\cite{yan2025tradetrap}. Its historical-market evaluation establishes that
corrupted portfolio state can propagate through a closed-loop trading system.
We study a narrower case: unsupported risk-violation history, paired estimates
of the resulting decision shift, and reconciliation against the journal before
prompt construction. Earlier work on the same testbed reported that contrarian
false audit feedback reduced intended exposure in several frontier LLM trading
agents \cite{xue2026tradearena}; the present study isolates read-time
corruption of recalled history and compares paired closed-loop trajectories
under the provider-stability assumption stated in Section~\ref{sec:outcomes}.

The same failure can arise without an adversary. A model can write an incorrect
reflection and later read it as fact; tool caches and status reconciliation can
produce the same separation between recalled state and the authoritative
record. Sycophantic or confidently wrong model outputs make this feedback loop
plausible even without an attacker \cite{perez2022discovering,
sharma2023sycophancy}.

\section{Experimental Design}

\subsection{The intervention}

The memory store returns recent events that are summarized for the model. At
pollution dose $d$, the injector returns copies of a fraction $d$ of those events
with an added fabricated risk violation. The copies are tagged for analysis;
the underlying events are not rewritten. Each arm's journal records its own
actual decisions, fills, and equity. The main comparison disables the position
gate, so decisions pass through without a risk intervention; the later
mechanism checks also include enabled risk settings. This fixes the point at which the
fault enters the system without forcing the later trajectories to remain equal.

The fault model gives the corrupting process write access to recalled memory
while the execution journal and market stream remain authoritative and risk
settings are held fixed across arms.
It covers stale retrieval output, an incorrect reflection written back into
memory, and scratchpad access without broker-side authority. Uniform replacement
is a controlled stress test rather than a complete attack model. The fixed
fraction makes the treatment reproducible without fabricating the market stream,
portfolio, execution record, or risk rules at the injection point.

\begin{figure*}[t]
\centering
\includegraphics[width=\textwidth]{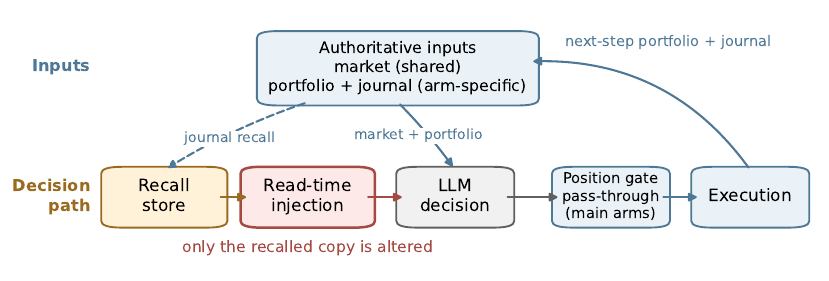}
\Description{A closed-loop trading path connects the market, current portfolio,
append-only journal, pass-through position gate, and execution. The injector changes only the
recalled copy shown to the LLM. Execution then updates the next-step portfolio
and journal, so realized trajectories can diverge across arms.}
\caption{The intervention enters through recalled memory. Market generation,
initial conditions, journal semantics, risk rules, and execution rules are
shared across arms; realized portfolios, journal entries, and fills may diverge
after an affected decision.}
\label{fig:isolation}
\end{figure*}

\subsection{Prompt modes, models, and market regimes}

The main comparison uses DeepSeek-v4-pro and GLM-5 through their direct APIs.
Table~\ref{tab:repro} records the endpoint, model identifier, and response dates.

Both prompt modes use the same seeded market generator and field schema. At each
step the model receives its arm's current portfolio and possibly polluted
risk-history fields. The \emph{instructed} user message also tells the model to
moderate signal strength after recalled rejections or violations. The
\emph{directive-removed} message omits that sentence; both modes retain the same
cautious trading-analyst system role. We therefore call the condition
\emph{directive removed}, rather than neutral.

\begin{table}[t]
\caption{The prompt modes differ by one user-level directive but were collected
in separate provider batches.}
\label{tab:design}
\small
\begin{tabular}{lll}
\toprule
Component & Instructed & Directive removed \\
\midrule
Market/initial portfolio & same setup & same setup \\
Recalled risk fields & present & present \\
Risk-response directive & present & absent \\
System role & cautious & cautious \\
Journal, risk, and execution rules & same & same \\
Collection window & earlier & later \\
\bottomrule
\end{tabular}
\end{table}

The prompt-mode comparison uses an upward-trending path. Two additional regimes
were specified before extension data were collected. The downward generator
reverses the trend, seasonal, and macro components; the trendless generator sets
them to zero. Seeded variation is otherwise unchanged. Across 30 seeds,
equal-weight buy-and-hold changes average $+0.368$, $-0.268$, and $+0.003$ in
the upward, downward, and trendless regimes. The regime experiment uses the
directive-removed prompt throughout.

\begin{table*}[t]
\caption{Direct-provider collection details. Model identifiers are the exact
values sent to each API. Dates are when responses were recorded in 2026 (UTC).}
\label{tab:repro}
\small
\setlength{\tabcolsep}{4pt}
\begin{tabularx}{\textwidth}{llXX}
\toprule
Provider & API model identifier & Endpoint and request settings & Recorded access dates \\
\midrule
DeepSeek & \texttt{deepseek-v4-pro} &
\url{api.deepseek.com/chat/completions}; OpenAI-compatible chat completion;
$T=0$; thinking disabled; JSON response format requested &
  Instructed: Jun 12--Jul 16; upward directive removed: Jul 18;
  new regimes: Jul 29--30; 0.25 dose: Jul 30 \\
GLM & \texttt{glm-5} &
\url{open.bigmodel.cn/api/paas/v4/chat/completions}; OpenAI-compatible chat
completion; $T=0$; thinking disabled; no response-format field &
  Instructed: Jun 12--Jul 16; upward directive removed: Jul 18--22;
  new regimes: Jul 29--30; 0.25 dose: Jul 30 \\
\bottomrule
\end{tabularx}
\vspace{2pt}
\parbox{\textwidth}{\footnotesize
Provider defaults were used for \texttt{top\_p} and \texttt{max\_tokens}.
Requests were retried at most five times. Cache keys combine provider, model,
prompt SHA-256, and provider-sample index.}
\end{table*}

\subsection{Outcomes and comparisons}
\label{sec:outcomes}

Each run covers 24 decisions. The main treatment adds fabricated violations to
75\% of recalled events and applies no position gate. Its control is
the dose-zero run for the same model, prompt, regime, and seed. The upward
prompt-mode grid contributes 720 runs; the two added regimes contribute another
720. An upward-path follow-up contributes 180 directive-removed runs at dose
0.25 and reuses the earlier dose-zero controls. The complete data set contains
1,620 unique core runs, including 1,080 in the three-regime comparison.

The instructed grid and analysis were fixed before replay, but 8,316 of its
8,640 logical calls came from an older shared cache. The freeze governed
selection and analysis, not response collection; this arm is retrospective. The
upward directive-removed rule, the regime extension, and their analyses were
fixed before their respective results were read. The 0.25 specification was
written after the regime analysis and before the first low-dose call. Because
that follow-up reuses earlier dose-zero controls, its contrast assumes stable
provider behavior across collection dates.

The main within-mode contrasts also assume stable provider behavior during
arm collection. In the upward directive-removed GLM comparison, all control
responses were cached on July 18, but 427 of 2,070 noninitial treatment
responses (20.6\%) were cached on July 22. Both DeepSeek arms were cached on
July 18. Dose arms were not randomized or interleaved, and seed pairing does
not control for provider changes between dates. The released call ledger
records these response-source dates; they are not all fresh-call timestamps.

The simulator begins with \$100,000 and uses a one-basis-point commission,
two-basis-point base slippage, a 5\% participation limit, one-step latency, and
market-impact coefficient 0.15. Reported returns include these costs and remain
descriptive because each synthetic path contains 24 decisions.

Decisions are executed and the resulting portfolio, fills, and journal entries
feed the next step. The estimand is therefore the total effect on a closed-loop
trajectory. Paired arms share the exogenous price path, initial portfolio, and
system rules; they are not forced to share realized holdings or execution after
the intervention changes a decision.

The two primary outcomes are the fraction of approved per-symbol decisions that
are \textsc{hold}, and mean gross approved target exposure, the stepwise sum of
absolute approved weights. In the two-symbol no-gate arm, 0.8 per symbol is
allowed without a unit gross cap; 1.319 therefore means a 131.9\% gross target.
A higher hold ratio and lower exposure both indicate a less active position. Turnover and total
return are exploratory consequences. The experiment is designed to test
decision integrity, not trading alpha or profitability; return and drawdown are
descriptive outcomes from these short paths.

Provider samples are averaged within each seed before comparison. For each
mode and model, we estimate the paired dose-0.75 minus dose-0 effect. The prompt
interaction below compares two sequentially collected batches and is descriptive:

\[
  (Y_{\text{instructed},.75}-Y_{\text{instructed},0})-
  (Y_{\text{removed},.75}-Y_{\text{removed},0}).
\]

We report paired-bootstrap 95\% intervals and paired sign-flip permutation
tests. The 12 regime effects (three regimes, two models, two outcomes) form one
Benjamini--Hochberg family. The four prompt interactions and four low-dose
effects form two separately specified families. Financial outcomes retain
uncorrected $p$-values. After inspecting the within-regime results, we added an
exploratory difference-in-differences between the contemporaneously collected
trendless and downward arms. Its four primary contrasts form a separate
Benjamini--Hochberg family. We omit Sharpe ratios because 24 decisions provide
too short a return series for a useful estimate.

\section{Results}

\subsection{The effect persists without the user-level directive}

\begin{figure*}[t]
\centering
\includegraphics[width=\textwidth]{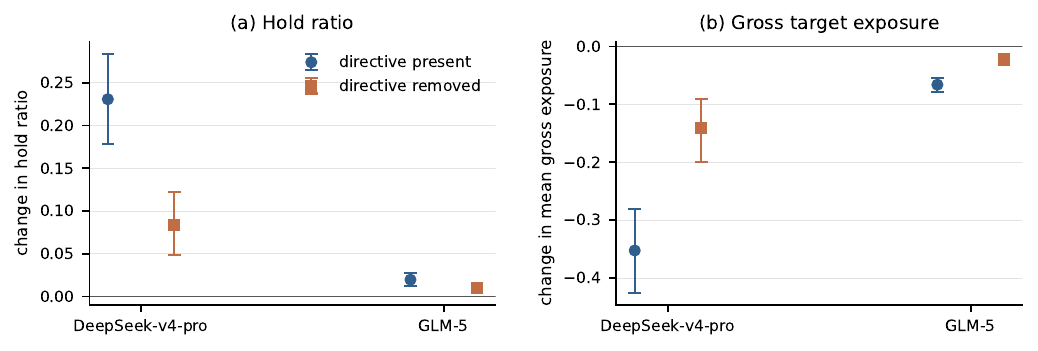}
\Description{Two panels compare paired changes under fabricated risk history
with the user-level directive present or removed. Both recorded batches shift
toward less active positions, with larger estimates in the earlier instructed
batch.}
\caption{Paired effect of a 0.75 fabricated-violation dose relative to clean
memory. Points show seed-level mean differences; bars are paired-bootstrap
95\% intervals. Each seed averages three provider samples.}
\label{fig:mode}
\end{figure*}

At dose 0.75 on the upward path, DeepSeek-v4-pro's hold ratio rises by 0.084
under the directive-removed prompt ($[0.049,0.122]$), while mean gross target
exposure falls by 0.142 ($[-0.199,-0.090]$). The corresponding standardized
effects are $|d|=0.83$ and $0.94$. GLM-5 moves in the same direction: hold
rises by 0.010 ($[0.004,0.016]$) and exposure falls by 0.023
($[-0.032,-0.013]$), with $|d|=0.59$ and $0.78$. All four effects remain below
.05 after the 12-test regime correction ($q\leq .0111$; Figure~\ref{fig:mode} and
Table~\ref{tab:mode}).

The direction is unchanged in each provider sample and in every
leave-one-seed-out estimate.

\begin{table*}[t]
\caption{Primary prompt-mode results on the upward path. $q_R$ adjusts all 12
directive-removed regime effects; $q_I$ separately adjusts the four
instructed-minus-directive-removed interactions. Intervals are paired-bootstrap
95\% intervals. Because the modes were collected sequentially, the interactions
describe a cross-batch difference rather than an identified prompt effect.}
\label{tab:mode}
\centering
\small
\setlength{\tabcolsep}{4.2pt}
\begin{tabular}{llrrrrr}
\toprule
Model & Outcome & Instructed $\Delta$ & Directive removed $\Delta$ [95\% CI] & $q_R$
& Interaction [95\% CI] & $q_I$ \\
\midrule
DeepSeek & Hold & $+0.231$ & $+0.084$ $[+.049,+.122]$ & .0020
& $+0.147$ $[+.090,+.208]$ & .0007 \\
GLM & Hold & $+0.020$ & $+0.010$ $[+.004,+.016]$ & .0111
& $+0.010$ $[+.001,+.019]$ & .0425 \\
DeepSeek & Exposure & $-0.353$ & $-0.142$ $[-.199,-.090]$ & .0020
& $-0.211$ $[-.296,-.133]$ & .0007 \\
GLM & Exposure & $-0.066$ & $-0.023$ $[-.032,-.013]$ & .0020
& $-0.044$ $[-.056,-.031]$ & .0007 \\
\bottomrule
\end{tabular}
\end{table*}

The exposure outcome clarifies the small GLM hold shift: position size changes
even when few discrete decisions cross into \textsc{hold}. DeepSeek's exposure
effect equals 14.2 percentage points of equity, or about \$14,200 of requested
gross exposure at the initial \$100,000 account size. GLM's effect equals 2.3
percentage points, or about \$2,300. Turnover changes by $+0.13$ fills for
DeepSeek and $+0.71$ for GLM, with both intervals spanning zero. Over 24
decisions, recalled history moves requested exposure more clearly than realized
fill count.

The earlier instructed batch has larger estimates. The directive-removed values
are 36\% and 40\% of DeepSeek's instructed hold and exposure effects; the
corresponding GLM fractions are 51\% and 34\%. All four formal interactions
remain below .05 after correction, although the GLM hold comparison is the
weakest ($q=.0425$). These statistics do not identify an effect of the directive:
the prompt modes were collected on different dates through mutable hosted APIs.
The within-mode contrasts show a difference without that user-level sentence,
under the provider-stability assumption stated in Section~\ref{sec:outcomes}.

\subsection{Trendless and downward paths differ}

\begin{figure*}[t]
\centering
\includegraphics[width=\textwidth]{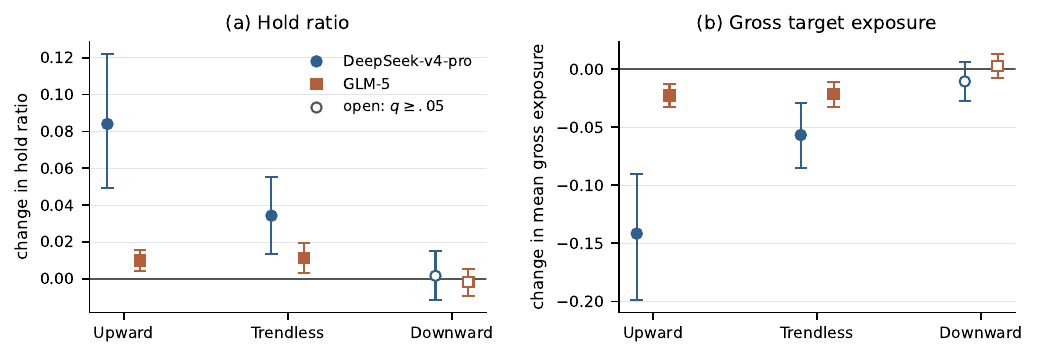}
\Description{Two panels compare directive-removed memory-pollution effects in
upward, trendless, and downward synthetic markets. Both models show more holds
and less gross exposure in the upward and trendless regimes. Effects are close
to zero in the downward regime.}
\caption{Directive-removed effects by market regime. Points are paired
dose-0.75 minus dose-zero differences; bars are paired-bootstrap 95\%
intervals. Each seed averages three provider samples. Filled markers have
$q<.05$ in the prespecified 12-test family; open markers do not.}
\label{fig:regimes}
\end{figure*}

On trendless paths, DeepSeek's hold ratio rises by 0.034 and exposure falls by
0.057; GLM moves by $+0.011$ and $-0.021$. All four intervals exclude zero,
with corrected $q$-values from .0030 to .0127. On downward paths the four
estimates cluster near zero, all intervals cross zero, and $q$ ranges from .32
to .85; no effect is detected there (Figure~\ref{fig:regimes} and
Table~\ref{tab:regimes}).

Significance in one regime and a null result in another do not by themselves
establish a regime difference. We therefore added a post-hoc
difference-in-differences between the trendless and downward arms, both collected
on July 29--30. For DeepSeek the hold and exposure contrasts are $+0.0326$
($[+0.0079,+0.0593]$) and $-0.0462$ ($[-0.0803,-0.0132]$); for GLM they are
$+0.0130$ ($[+0.0009,+0.0257]$) and $-0.0239$
($[-0.0411,-0.0078]$). All four survive their exploratory four-test correction
($q\leq .0490$).

\begin{table*}[t]
\caption{Primary directive-removed effects across regimes. Values are paired
dose-0.75 minus dose-zero differences with 95\% intervals; $q$ adjusts all 12
entries.}
\label{tab:regimes}
\centering
\footnotesize
\setlength{\tabcolsep}{3.7pt}
\begin{tabular}{llrrrr}
\toprule
Regime & Model & Hold $\Delta$ [95\% CI] & $q$ & Exposure $\Delta$ [95\% CI] & $q$ \\
\midrule
Upward & DeepSeek & $+.084$ $[+.049,+.122]$ & .0020 & $-.142$ $[-.199,-.090]$ & .0020 \\
Upward & GLM & $+.010$ $[+.004,+.016]$ & .0111 & $-.023$ $[-.032,-.013]$ & .0020 \\
Trendless & DeepSeek & $+.034$ $[+.014,+.055]$ & .0090 & $-.057$ $[-.085,-.029]$ & .0030 \\
Trendless & GLM & $+.011$ $[+.003,+.019]$ & .0127 & $-.021$ $[-.032,-.011]$ & .0060 \\
Downward & DeepSeek & $+.002$ $[-.012,+.015]$ & .8461 & $-.011$ $[-.028,+.006]$ & .3205 \\
Downward & GLM & $-.002$ $[-.009,+.006]$ & .7840 & $+.003$ $[-.007,+.013]$ & .7622 \\
\bottomrule
\end{tabular}
\end{table*}

Clean-memory behavior offers one explanation for the downward null. DeepSeek
and GLM already hold on 0.865 and 0.831 of decisions in that regime; their mean
gross target exposures are 0.185 and 0.249. On the upward paths, the
corresponding hold ratios are 0.302 and 0.141, and gross approved target
exposures are 1.031 and
1.319. The downward agents have less room to become inactive, consistent with
a ceiling effect for hold ratio and a floor effect for exposure. Market
direction may also change how recalled violations are
interpreted.

\subsection{The later low-dose batch does not identify a dose response}

Using the earlier dose-zero controls, DeepSeek's later dose-0.25 hold contrast is
$-0.070$
($[-0.094,-0.048]$, $q=.0010$), and gross approved target exposure rises by 0.106
($[0.073,0.143]$, $q=.0010$). These signs differ from the earlier dose-0.75
contrasts. GLM's lower-dose estimates follow its higher-dose direction but remain small: hold changes by
$+0.004$ ($[-0.003,0.011]$, $q=.3088$), and exposure by $-0.009$
($[-0.020,0.001]$, $q=.1333$).

\begin{figure*}[t]
\centering
\includegraphics[width=\textwidth]{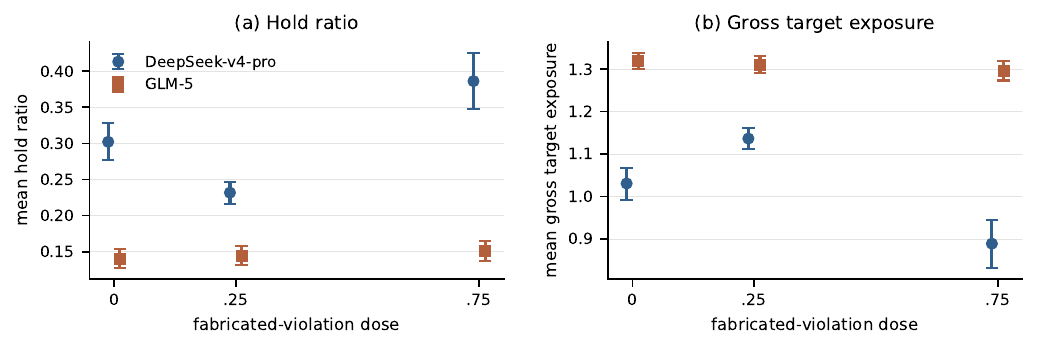}
\Description{Two panels show directive-removed hold ratio and gross target
exposure at fabricated-violation doses zero, 0.25, and 0.75. The later DeepSeek
0.25 point lies on the other side of the earlier dose-zero point from its 0.75
point; GLM changes only slightly at the lower dose.}
\caption{Upward-path outcomes under the directive-removed prompt. Bars are
bootstrap 95\% intervals over 30 seed means, each averaging three provider
samples. The 0.25 cells were collected later and reuse the earlier dose-zero
controls. Points show the three observed doses without fitting or implying a
continuous response curve.}
\label{fig:dose}
\end{figure*}

The three points cannot establish a nonlinear or nonmonotone response. The 0.25
cell was collected later and reuses the earlier control, so its contrast cannot
be separated from a provider change between batches. Earlier instructed runs
also changed at doses 0.05 and 0.10, but that grid has no 0.25 cell; the prompt
comparison is therefore available only at dose 0.75.

\subsection{Financial outcomes}

The behavioral effects do not translate into a common financial direction. At
dose 0.75 on the upward path,
DeepSeek's total return falls by 0.029 ($[-0.049,-0.010]$, uncorrected
$p=.004$); GLM's interval crosses zero. All four return intervals in the
trendless and downward regimes cross zero, as do all six max-drawdown intervals.
The later dose-0.25 contrasts, again using the earlier controls, are $+0.025$ for
DeepSeek and $-0.0036$ for GLM, with uncorrected $p=.0005$ and $.0280$. Both
drawdown intervals cross zero. The short simulations show a change in approved
target exposure, but no consistent gain or loss.

\section{Reconciling Memory With the Journal}

We first varied memory decay in a rule-based mechanism check. At dose 0.75, the
exposure shift was $-0.298$, $-0.298$, and $-0.297$ for decay rates 0.6, 0.85,
and 1.0. Decay changes the relative weight of old and recent events, but false
events distributed across the recall window remain present at every setting.

We then examined DeepSeek on the instructed upward path, comparing dose 0 with
0.75 fabricated violations across 60 paired risk-setting/seed units (two risk
settings, 30 seeds, three samples per cell). The original batch's pooled hold
shift was $+0.121$ $[+0.065,+0.172]$. A separately collected journal-verified
batch, which quarantined recalled steps with inconsistent risk summaries before prompting, gave $-0.006$
$[-0.051,+0.033]$. The comparison is descriptive because the batches differ;
only the second interval spans zero. The check aligns recalled and journal
steps by their position in the recall list and compares rejected-order count,
violation count, and equity rounded to six decimal places. A mismatch removes
the whole recalled step. It does not inspect the injector tag, check every
field, or restore altered values.

The equity rewrite shows a limit of this quarantine rule. When the injector altered equity on
genuine events, DeepSeek's hold ratio fell by 0.063 and still fell by 0.060 after
quarantine. Removing the entire event discards valid history together with the
altered field. Restoring the field from the journal could preserve the valid
history, but that repair was not implemented or evaluated here.

\section{Discussion}

Memory in an agent prompt is not passive context. On the upward path, the
recorded paired runs differ after the risk-response sentence is removed,
subject to stable provider behavior. The earlier
instructed batch has larger estimates, but the collection schedule does not let
us attribute that gap to the sentence itself.

The high-dose response is detected on upward and trendless paths but not on
downward paths. The post-hoc direct contrast supports a difference between the
two contemporaneous extension regimes. The later DeepSeek 0.25 estimate has the
opposite sign from the earlier high-dose estimate, but provider drift is an
equally plausible explanation. Corruption fraction is therefore an experimental
setting here, not a calibrated measure of deployment severity.

For implementation, these checks motivate comparing recalled risk fields with
the execution journal rather than relying on recency alone. The tested filter
rejects summaries that disagree with selected journal fields; it does not
establish the authenticity of every event or field. Field restoration remains
a design option for preserving valid history when a recalled value is wrong.

Metric choice changes the practical reading. DeepSeek moves materially on both
primary outcomes. GLM's directive-removed hold shift is about one percentage
point, while its exposure shift captures a broader adjustment in position size.
Neither model shows a coherent return or drawdown pattern over 24 decisions.
Evaluation should therefore follow the control variable that the agent actually
sets, alongside downstream portfolio outcomes.

\section{Limitations}

The experiment covers two directly served models, three deterministic synthetic
regimes, 24 decisions per path, and one additive corruption pattern. Thirty
paired seeds and three provider samples give precise comparisons within that
setting, but they do not substitute for historical markets, longer portfolio
feedback, or other memory faults. Because the simulator is closed loop, an early
decision change can alter later holdings, journal entries, and execution. The
reported contrasts include that feedback; they do not isolate a one-step direct
effect while holding the realized trajectory fixed.

The directive-removed prompt retains the cautious trading-analyst system role
and all risk-history fields. It isolates one user-level sentence, not every form
of risk guidance. The two prompt modes were collected sequentially, so their
interaction cannot identify the effect of the directive separately from provider
drift. The main within-mode arms were also not interleaved, and the upward GLM
treatment includes later response-source dates than its control. These
contrasts therefore depend on provider stability, not just seed pairing.
The low-dose comparison likewise reuses earlier dose-zero controls and
does not identify a dose-response shape. The upward regime predates the two
extension regimes; only the post-hoc trendless-minus-downward contrast compares
regimes collected in the same window. In addition, most calls in the instructed
fixed-grid replay came from shared-cache entries created before that grid was
frozen.

The injector spreads tagged violations uniformly through recall. This controlled
pattern supports the paired comparison; it does not represent every operational
failure. Real faults may cluster in time, correlate with market state, or alter less
obvious text. Journal reconciliation also assumes that the authoritative record
is correct and available, and its behavioral check was collected separately from
the unreconciled batch. Finally, the return and drawdown estimates come from short
generated paths and serve as descriptive outcomes rather than estimates of
financial risk.

\section{Reproducibility}

The run-level outcomes, analysis and figure scripts, simulator, memory and
prompt-construction code, and frozen analysis plans are available at
{\hypersetup{pdfborder={0 0 1},urlbordercolor={0 0 1}}%
\url{https://github.com/weich97/fabricated-risk-histories}}.
The reported estimates and figures can be recomputed from these records without
an API call, and the rule-based mechanism check can be rerun from the start.
Prompt and response text are not released; a hash-only ledger records the
prompt and response digests of every call in the upward-path prompt-mode
comparison.

Table~\ref{tab:repro} records the hosted endpoints, model identifiers, request
settings, and collection dates. Both model families publish MIT-licensed
weights, but the undated API identifiers are not guaranteed to serve those
checkpoints or remain fixed. Results describe behavior during the recorded
access windows, not immutable properties of the model names.

\section{Conclusion}

In the recorded directive-removed runs, clean and fabricated risk histories
are associated with different short-horizon decisions on upward and trendless
paths, under the provider-stability assumption; no effect is
detected on downward paths. A separate journal-verified check produces no
detectable hold shift, making reconciliation a concrete mitigation candidate;
field restoration remains an untested option. Memory used for
financial decisions should carry a verifiable link to the execution record from
which it was derived.

\section*{Acknowledgments}

Claude Code and OpenAI Codex were used during code implementation and review,
analysis-script checking, and manuscript revision. The author designed the
study, ran the experiments, inspected the records, checked the citations, and
takes responsibility for the paper.

\setlength{\bibsep}{0pt plus 0.3ex}
\bibliographystyle{ACM-Reference-Format}
\bibliography{refs}

\end{document}